# Ferroelectric nematic microdroplets

M. M. Majewska[1], G. Toupalas[2], P. W. Majewski[1], D. Pociecha[1], B. Paterczyk[4], N. Vaupotic[3,6], A. Klemenc[3], P. Kula[5], N. Rychłowicz[5], T. M. Swager[2], E. Gorecka[1]*

[1] Faculty of Chemistry, University of Warsaw, Warsaw, Poland
[2] Massachusetts Institute of Technology (MIT), Department of Chemistry, Cambridge, MA, USA
[3] University of Maribor, Faculty of Natural Science and Mathematics, Maribor, Slovenia
[4] Faculty of Biology, University of Warsaw, Warsaw, Poland
[5] Military University of Technology, Warsaw, Poland
[6] Jozef Stefan Institute, Ljubljana, Slovenia

**Abstract:** Emulsions with microdroplets of ferroelectric nematic ($N_F$) and twist-bend ferroelectric nematic ($N_{TBF}$) phases with helical arrangement of molecules were investigated. The $N_F$ droplets exhibit a twisted bipolar configuration, whereas the $N_{TBF}$ droplets display a concentric arrangement of the helices, with visible faceted pattern which clearly suggests that the continuous bending of the helix axis is energetically unfavorable. The geometrical frustration resulting from decreasing circumference towards the droplet’s center or its pole, limits the number of helical turns that can be accommodated therefore the surface of $N_{TBF}$ droplets is decorated with edge dislocations. The distinct polar configurations of $N_F$ and $N_{TBF}$ droplets are further reflected in their markedly different responses to an applied electric field.

## *Introduction:*

Liquid crystalline materials when confined to the micron scale display a range of fascinating phenomena. Unlike bulk liquid crystals, where the director may be uniformly oriented over macroscopic distances, in confined geometries, the director field structure is controlled by the surface anchoring and competing elastic energy. Spherical droplets of nematic liquid crystals, with strong homeotropic surface anchoring display director fields with a radial configuration, with a hedgehog point defect at the droplet center. For tangential (planar) surface anchoring, the director often adopts a bipolar geometry, featuring two surface-bound boojums at antipodal points (Fig. 1a). However, depending on elastic energy, the director field may also exhibit more complex geometry such as a twisted structure, wherein near the center of a droplet, the director aligns along the bipolar axis but progressively acquires an azimuthal component as it moves from the axis towards the droplet surface (Fig. 1b)[1]. Such geometry is natural for chiral nematics, however spontaneous breaking of mirror symmetry in droplets is also observed in non-chiral materials, in which twist deformation has a low energetic cost, while splay and bend deformations are energetically expensive[2,3]. Herein, we focus on droplets comprising ferroelectric nematic, $N_F$, and helical ferroelectric, $N_{TBF}$, materials**.** The polar nature of material is expected to play a crucial role in determining director topology of microdroplets. Ferroelectric nematic phases are made of molecules with large dipole moments (typically of the order of 10 D), that align along a common direction. At the N to $N_F$ phase transition, the head-to-tail molecular equivalence, $\mathbf{n} = -\mathbf{n}$, is broken giving rise to a spontaneous electrical polarization along the nematic director, which becomes a true vector[4,5,6].

Recently, a heliconical ferroelectric nematic, $N_{TBF}$, phase was also identified[7], which is a polar analog of the heliconical nematic $N_{TB}$ phase[8,9,10]. Due to the helix formation in this phase, spontaneous electric polarization is partially compensated, with the remaining component oriented along the helix axis. The phase is characterized by a submicron pitch, typically of the order of a few hundred nanometers, which is substantially larger than that of the non-polar $N_{TB}$ phase. The intrinsic polarity of the material is anticipated to be a key factor influencing the director field topology within microdroplets. In particular, the termination of polarization at the surface would give rise to bound depolarization charges, which generate a depolarization field. To minimize the associated electrostatic energy, the polar system tends to adopt director configurations with a domain structure that reduces the accumulation of bound charges. In solid ferroelectric thin layers or nanoparticles, this leads to the formation of topologically-nontrivial polarization textures, including skyrmions and hopfions [11]. In ferroelectric nematic liquids, the additional effects related to elastic energy are also expected to play a role, which can significantly affect the stability of certain director geometries. In particular, bend-dominated configurations, such as polarization vortices, may be energetically favored over splay-dominated ones, as they can reduce the electrostatic energy associated with the depolarization field[12,13].

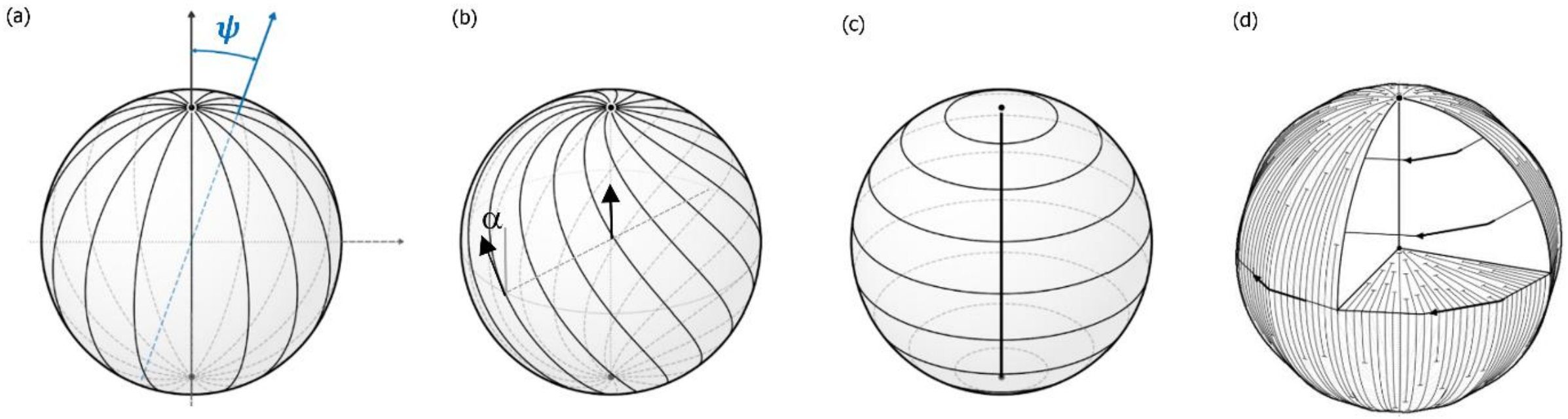

Fig 1. The symmetry axis of droplet (bipolar axis for bipolar and twisted bipolar configuration and dislocation axis for concentric configuration) is at angle $\psi$ to light propagation direction (droplets with two basic geometries with $\psi = 0$ and 90 degree were mainly considered for observations). The exact parameter describing nematic director field in the droplets and light propagation direction are defined in SI (‘Modeling of microdroplet structure’) and in figures S1-S2. Basic director configurations in nematic microdroplets with planar anchoring at the surface: (a) bipolar, (b) twisted bipolar, $\alpha$ defines the twist angle of director between the surface and the droplet center and (c) concentric. Proposed model of helix arrangement in the microdroplet made of heliconical $N_{TBF}$ phase, arrows show the direction of the helix, helical axes follow approximately circular paths around the droplet axis, the solid lines along the radius and meridians show the distance related to the helical pitch, the faceting produce a discontinuous change of the helix direction instead of the continuous helix bending. As circumference of the azimuthal paths becomes progressively smaller, fewer helical turns can be accommodated, therefore edge dislocations, marked by T-shaped symbols, have to be formed (d).

## ***Results and Discussion:***

Two multicomponent mixtures: NTBF005 and NF0063 were studied, designed to form polar nematics: $N_F$ or $N_{TBF}$ at room temperature; the lack of long range positional order in the nematic phases was proved by X-ray diffraction (Fig. S5). Both materials show spontaneous electric polarization of about 2.5 $\mu C/cm^2$ (Fig. S6), which is smaller than observed for typical proper ferroelectric single component liquid crystal materials[14]. The helical pitch in the $N_{TBF}$ phase of NTBF005 at room temperature is ~ 440 nm, and increases with heating as the system approaches transition to the uniform $N_F$ phase (Fig. S7). To prepare stable aqueous emulsions, sodium dodecyl sulfate (SDS) or Triton-X 100 (TX100) surfactants were used. The materials show weak autoflorescence in the visible range (Fig. S8), to enhance the fluorescence effect, both SDS or TX100 surfactants were used together with small amounts of anisotropic fluorescent dyes (Lumogen-F-Red305, *N,N′-Bis(2,6-diisopropylphenyl)-1,6,7,12-tetraphenoxy-3,4,9,10-perylenetetracarboxylic diimide* or BTBP N,N′-bis(2,5-di-tert-butylphenyl)-3,4,9,10-perylenedicarboximide and BPP *N,N′-Bis(3-pentyl)perylene-3,4,9,10-bis(dicarboximide)*). The droplet diameters were kept below 100 μm, and typically between 20 and 50 μm (Fig. S13 and S14). The droplets were suspended either in water or glycerin, and both media gave similar director geometries. Several complementary techniques were used to study the droplets: bright field non-polarized and polarized-light microscopy, epifluorescence and confocal microscopy, and SHG (methodological details are given in SI). The experimental studies were complemented by theoretical modeling of the droplet structures. For clarity, our observations focused on two basic droplet orientations - with the symmetry axis oriented nearly parallel or nearly perpendicular ($\psi = 0°$ and $90°$, Fig. 1) to the direction of light propagation (Fig. 2 and Fig. 4). Bright field microscopic imaging with non-polarized light, was complemented by optical polarization microscopic imaging between crossed circular polarizers. In contrast to conventional imaging between crossed linear polarizers, this configuration ensures that the transmitted light intensity is independent of the azimuthal orientation of the sample's optical axis, while preserving sensitivity to the optical birefringence of the material. Due to the change of optical retardation, which depends on material birefringence and thickness, if light propagates parallel to the symmetry axis of the droplet, the optical texture appears as concentric rings, whereas if light passes perpendicular to symmetry axis, the droplet texture is characterized by a set of ellipsoids (Fig. 2 and Fig. 4).

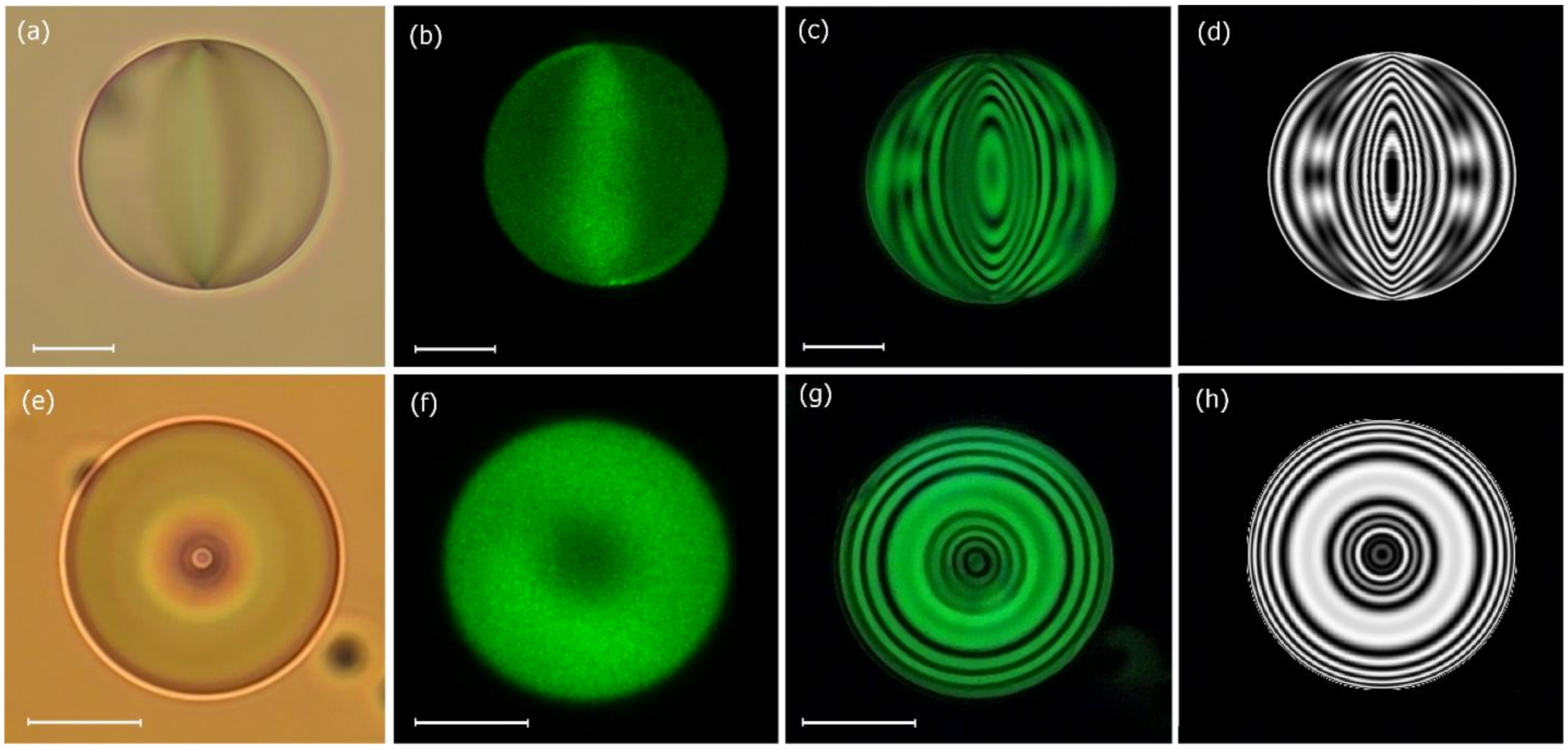

Figure 2. **Images of $N_F$ droplets** oriented with bipolar axis nearly perpendicular ($\psi = 90°$) (a-d) and parallel ($\psi = 0°$) (e-h) to the light propagation direction. (a, e) Bright field images, (b, f) autofluorescence images obtained with non-polarized excitation light, (c, g) images for droplets placed between crossed circular polarizers taken with monochromatic light, $\lambda = 530$ nm (d, h) simulation of the droplet image seen between crossed circular polarizers; parameters used for simulation: $\Delta n = 0.15$, $R_0 = 15.5$ μm, $\alpha_0 = 130°$, $\xi = 2$ for (d) and $R_0 = 11.5$ μm, $\alpha_0 = 100°$, $\xi = 1$ for (h), see SI. Scale bars correspond to 10 μm.

For $N_F$ material the droplet observation gives clear evidence for twisted bipolar geometry of director. The NF0063 material exhibits a weak green autofluorescence originating from one of the mixture components with corresponding fluorescence transition dipole moment oriented along the molecular long axis, that defines the director. When the bipolar axis of the droplet is oriented parallel to the light propagation direction, for non-polarized excitation light, the fluorescence intensity is strongly reduced in the center of the droplet (Fig. 2b), which is consistent with the orientation of the director along the light propagation direction. Conversely, when the bipolar axis is oriented perpendicular to the propagation direction (Fig. 2f), a pronounced fluorescence signal is observed along the bipolar axis. Under linearly polarized excitation, the fluorescence images exhibit a pronounced dependence on the orientation of the polarization of incident beam relative to the bipolar axis (Fig. 3). Stronger fluorescence is observed when the polarization of excitation beam is perpendicular to the bipolar axis (Fig. 3a-c).

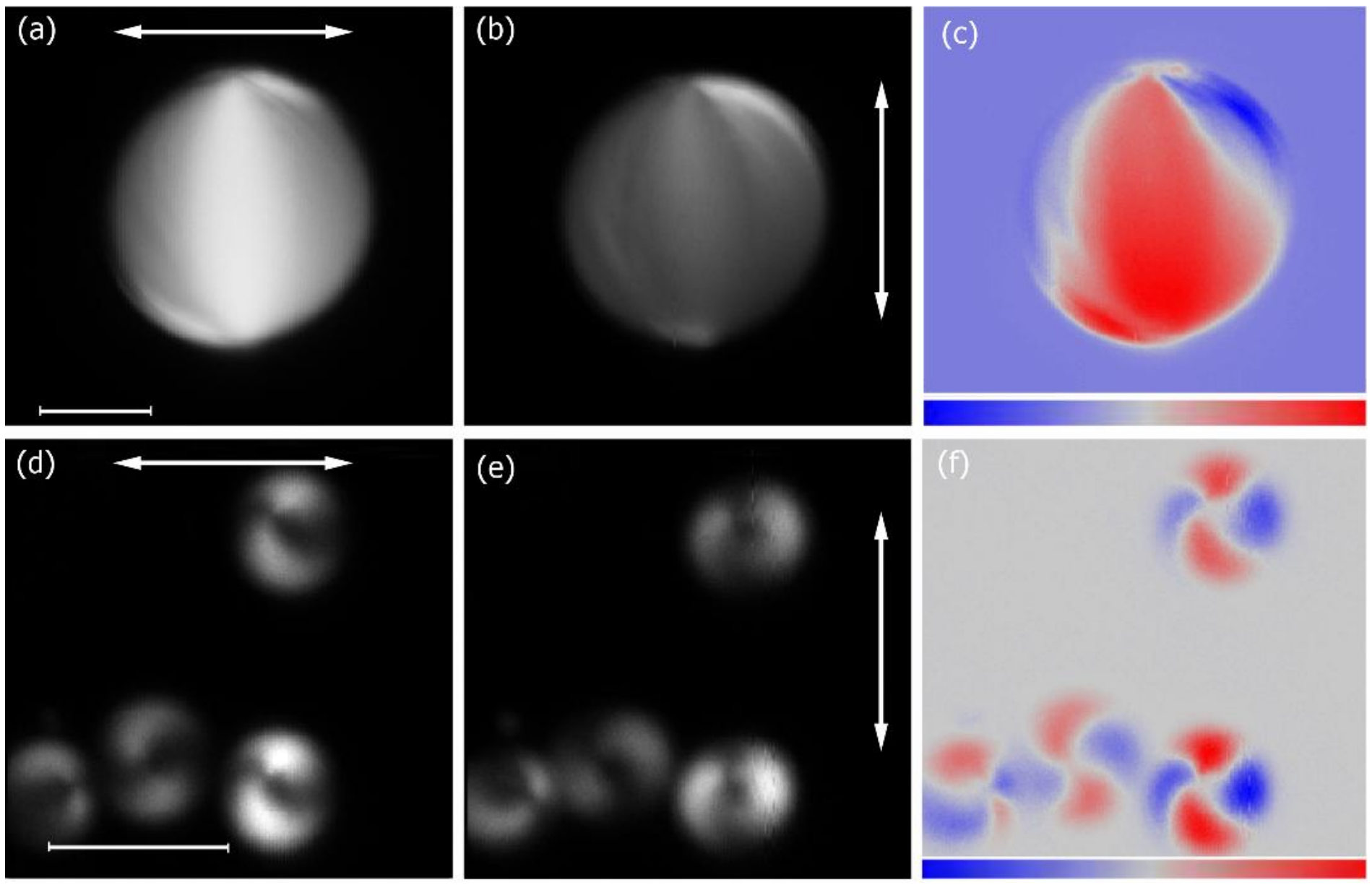

**Figure 3 Fluorescence confocal images of droplets made of $N_F$ phase upon excitation with linearly polarized light (488nm).** To enhance the fluorescence, 0.01wt % of anisotropic dye **BTBP** was added to the $N_F$ material. Droplets oriented with their bipolar axis perpendicular ($\psi = 90°$) (a-c) or parallel ($\psi = 0°$) (d-f) to light propagation direction are shown; arrows indicate electric field direction of incident beam. Scale bars correspond to 20 $\mu$m. (c, f) The difference in the intensity of fluorescence exited by vertically and horizontally polarized light, red and blue colors mark the regions with dominating vertical and horizontal excitation contribution. Note, that bipolar droplets with left and right twists can be distinguished.

This anisotropic response indicates a substantial transverse component of the director field and is consistent with the development of the director twist. In polarized fluorescence images, taken with light propagating along the bipolar axis the left and right-handed twisted configurations are evidenced by characteristic propeller-like textures (Fig.3d-f). Similar results were obtained using SHG method. In $N_F$ phase the strongest second harmonic signal is generated when polarization of incident light is parallel to the director. In $N_F$ droplets the signal is enhanced for polarization perpendicular to the bipolar axis, consistent with twisted bi-polar configuration (Fig. S10). The optical textures of droplets observed between crossed circular polarizers, with $\psi = 90°$ , exhibit distinct bright and dark elliptical regions elongated along the bipolar axis (Fig. 2c). Such pattern is consistent with images obtained by Jones-matrix simulations of twisted bipolar director configurations with a large twist (Fig. 2d). The twist angle, $\alpha$, defined as the angular director deviation at the droplet’s equator from the bipolar axis (Fig. 1, Fig. S1), characterizes the large $\approx 90°$ degree of twist in the bipolar configuration. Within the framework of the elastic theory developed for non-polar nematic liquid crystals, such a chiral twisted configuration is stabilized when the twist elastic constant $K_{22}$ is sufficiently small relative to the splay and bend elastic constants, $K_{11}$ and $K_{33}$, respectively[15]. The elastic free energy for the twisted bipolar structures observed in the polar NF0063 material may therefore reflect a similar competition between the splay, twist, and bend contributions.

The internal structure of the $N_{TBF}$ droplets differs markedly from that observed in the $N_F$ phase, and is more consistent with concentric configuration. A distinct defect line is observed along the central axis of the droplet (Fig. 4a). Additionally in the bright field image, taken with light propagating perpendicular to the droplet displays characteristic colors due to the selective reflection of light by the helical structure (Fig. 4a). These observations suggest a concentric geometry, wherein helices encircle the central disclination line. Microscopy images recorded for droplets placed between crossed circular polarizers reveal nested elliptical features, with sharp ends close to the major axis (Fig. 4c).

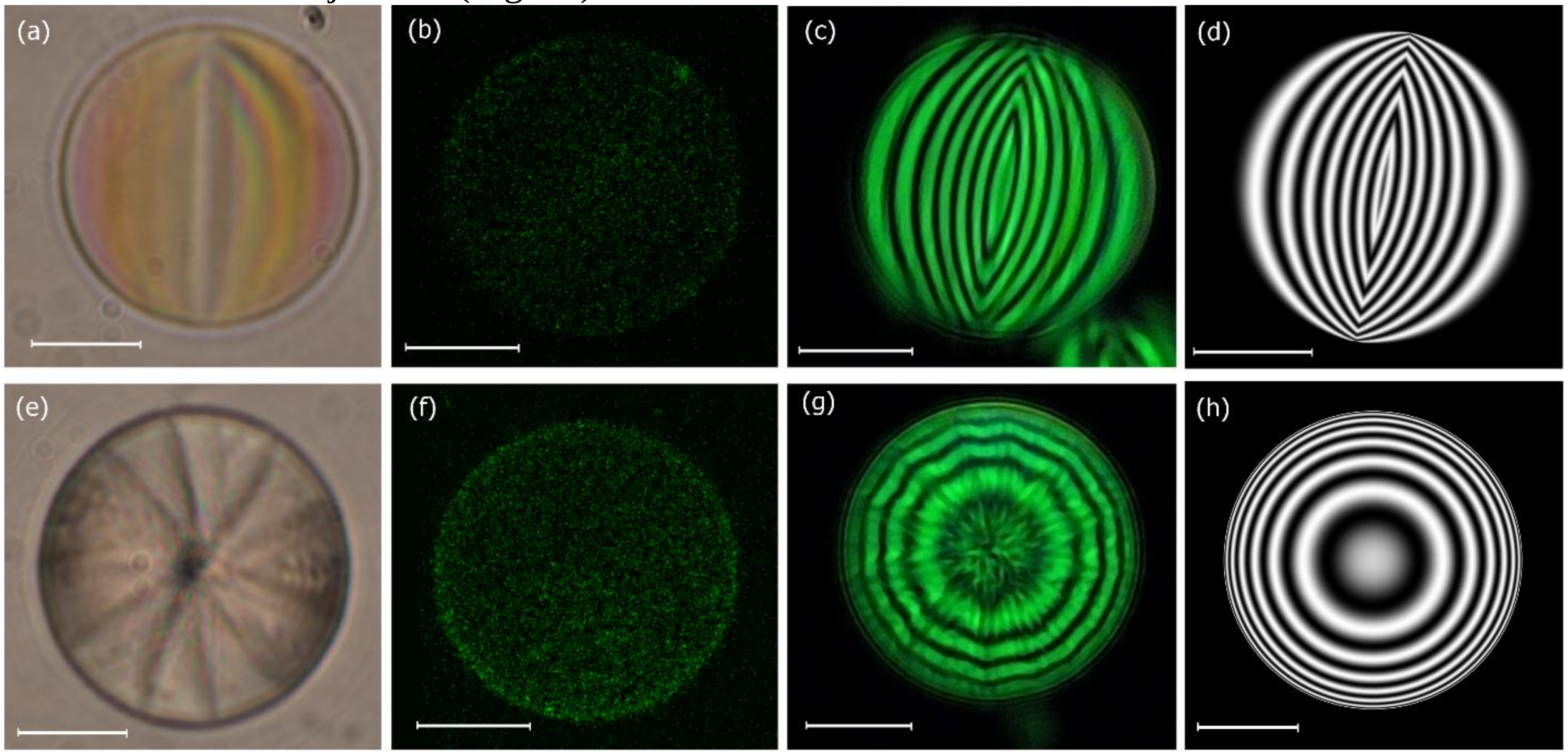

**Figure 4**. **Images of $N_{TBF}$ droplets** oriented with their axis nearly perpendicular ($\psi=90^o$) (a-d) and parallel ($\psi=0^o$) (e-h) to light propagation direction. (a, e) Bright field images, (b, f) autofluorescence images obtained with non-polarized excitation light (c, g) images for droplets placed between crossed circular polarizers, (d, h) simulation of the droplet image seen between crossed circular polarizers, parameters used for simulation:$\Delta n=0.13$, incident beam d) perpendicular to and (h) along the droplet axis. The radius of the simulated droplet is 14 μm in (d) and 15 μm in (h). In the image (e) clear faceting of the droplet is observed, the surface of the droplet is decorated with edge dislocations. Scale bars correspond to 10 μm.

The optical textures are consistent with Jones-matrix simulations wherein the helical axis follows approximately circular paths around the droplet axis. However, when the droplets are observed parallel to their disclination line defect, a faceted pattern becomes also apparent (Fig. 4e). This pattern is attributed to the presence of grain boundaries separating domains with slightly different azimuthal orientations of the helical structure (Fig. 1d). The faceting points to a pronounced anisotropy of the heliconical structure, in which a continuous bending of the helix axis is energetically unfavorable, thus promoting the formation of distinctly orientated domains. It should be noted that in a concentric geometry of helixes, energetic penalties increase toward the central axis and on the surface from the equator toward the poles. These features are a result of the circumference of the corresponding azimuthal paths becoming progressively smaller. Consequently, fewer helical turns can be accommodated at smaller radii without introducing strong distortions in the preferred periodic organization. This mismatch is relieved through the formation of edge-dislocation defects, arranged along meridional directions. These defects appear to contribute to the characteristic internal patterning observed in the droplets of $N_{TBF}$ phase (Fig. 4e). In addition, differences in the optically detected droplet director fields, the $N_F$ and $N_{TBF}$ droplets have contrasting responses to applied electric field (Fig. 5). The most pronounced difference is observed when the droplets are viewed parallel to their symmetry axis. In the $N_F$ phase, the droplet center undergoes displacement parallel to the direction of the applied electric field, while in the $N_{TBF}$ phase, the center moves perpendicular to the field (Fig. 5). This contrasting behavior reflects the spatial polarization associated with director configurations. Under electric field perpendicular to the bipolar axis of the $N_F$ phase the polar director field experiences a torque tilting the bipolar axis toward the field and disturbing the twisted geometry. Concentric $N_{TBF}$ phase droplets have initially polarization circulating symmetrically around the central disclination line. The tangential component of polarization on the one side of the sphere already points along electric field whereas on other side it is antiparallel to the electric field. Therefore the field expands the region with polarization parallel to the field and compresses the antiparallel region. Consequently, the central disclination line shifts sideways perpendicular to the electric field.

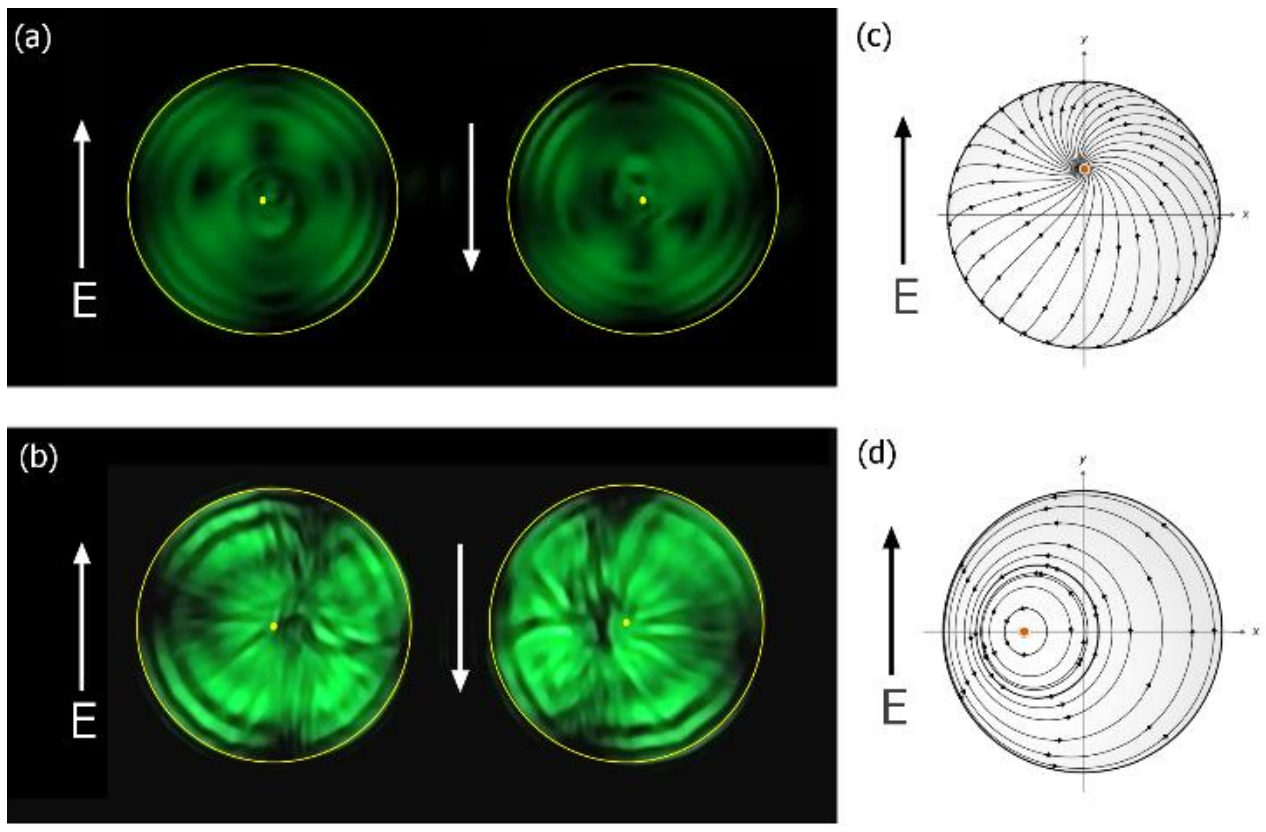

Figure 5. **Electric field response of the droplets** observed between crossed linear polarizers. In $N_F$ droplets (a) the center defect shifts along the field, whereas in the $N_{TBF}$ droplets (b) it shifts perpendicular to the electric field. The schematic drawing of the polarization field distortion under electric field in $N_F$ (c) and $N_{TBF}$ (d) droplets.

Three-dimensional confocal imaging revealed that, the poles of $N_F$ and $N_{TBF}$ spherical droplets display unequal autofluorescence intensities (Fig. S11). To investigate whether this asymmetry originates from an inhomogeneous distribution of fluorescent components of the liquid crystal mixture, both materials (NTBF005 and NF0063) were additionally doped with a few wt.% of a red-emitting fluorescent dye (Lumogen F-Red 305). A pronounced asymmetry in the dye distribution between the two poles was also observed (Fig. 6), with the dye predominantly localized near one pole. Interestingly, this preferential accumulation was not observed when a comparable concentration of the same dye was added to similar droplets formed with the non-polar room temperature nematogen, 5CB (inset Fig. 6a). In droplets formed by this nonpolar nematic liquid crystal, the fluorescence intensity remained homogeneously distributed throughout the droplet. These observations suggest that the polar character of the $N_F$ and $N_{TBF}$ phases enhance the asymmetric partitioning of the dye. The effect is unlikely to be directly associated with the presence of electric charges, induced by opposite splay distortions of the polarization field at the two poles of droplets. Such charges are natural for bipolar geometry, however for $N_{TBF}$ droplets with concentric geometry, the central defect is nonpolar disclination and doesn’t provide an obvious source of asymmetry.

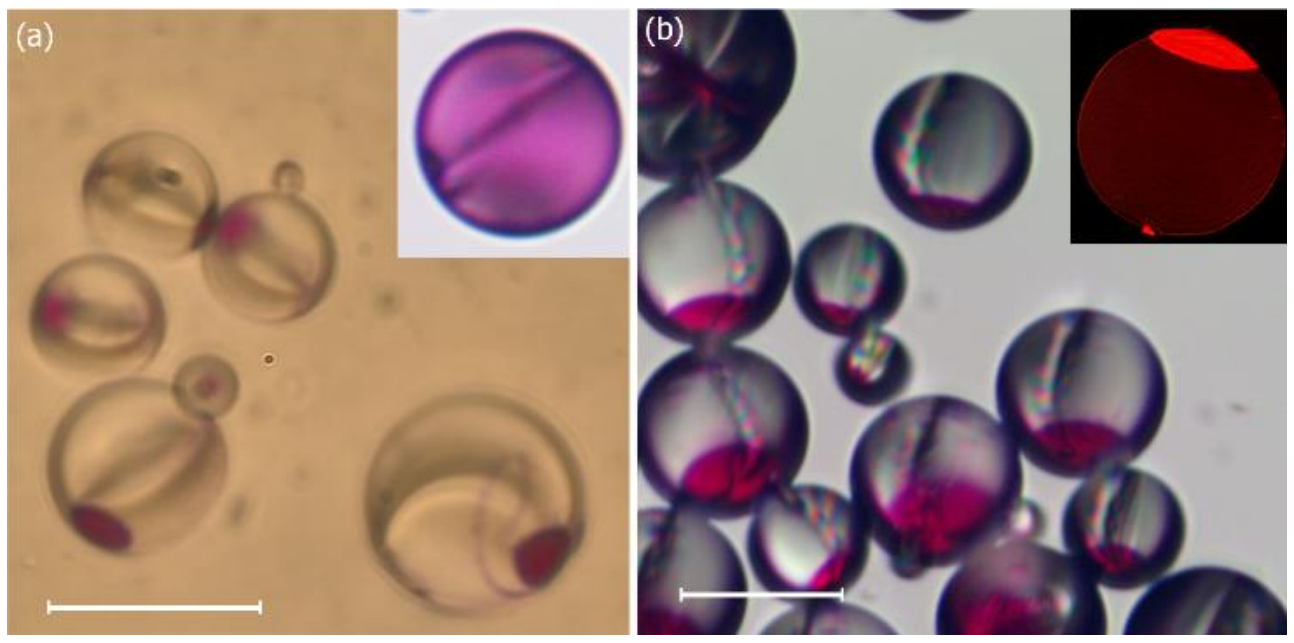

**Figure 6. Bright field images of the droplets made of material doped with dye** Lumgoen F-Red 305. (a) $N_F$ droplets with dye, in the inset droplet of 5CB (1,5-bis(4-cyanobiphenyl-4′-yl)pentane, model room temperature liquid crystal), doped with similar concertation of dye, (b) $N_{TBF}$ droplets, in the inset the fluorescence image of the droplet. Scale bars correspond to 20 μm.

Furthermore, a similar effect has been observed in certain bipolar droplets formed by nonpolar nematic materials with two topologically equivalent boojums, indicating that the phenomenon is not exclusive to polar nematic phases[16]. The origin of this asymmetry remains unclear. We speculate that the observed asymmetry may arise from a cooperative adsorption process initiated by stochastic molecular accumulation at one of the poles. Initial adsorption would locally modify the nematic ordering and interfacial properties, thereby making subsequent adsorption at the same location energetically more favorable. Such positive feedback would amplify an initially random difference between the two poles, ultimately resulting in pronounced asymmetric accumulation of the fluorescent species, despite the intrinsic symmetry of the bipolar configuration. Further evidence that the effect is not related to the surface charges is provided by the observation that two droplets readily coalesce when brought into contact with their dye-enriched poles facing each other. We would have expected that similarly changed poles would be repulsive rather than attractive. The resulting larger droplet exhibits a distinct dye-rich belt at the coalescence region (Fig. S12). This behavior suggests that the dye-enriched polar regions in case of $N_F$ droplets can have positive as well as negative charge.

## ***Conclusion:***

In conclusion, we have characterized $N_F$ and $N_{TBF}$ phases in spherical droplets to reveal elastic features and grain boundaries imposed by their structures. Microdroplets of the $N_F$ phase adopts a twisted bipolar configuration, in which the director follows curved azimuthal paths connecting the two boojums. The director, thus polarization progressively rotates away from a longitudinal direction from the bipolar axis to the droplet surface. The bipolar geometry is energetically preferred to a radial configuration, that would require a large charge at the droplet center together with strong bound charges at the surface, which would lead to a prohibitively high electrostatic energy. Nevertheless, the twisted bipolar structure still generates bound surface charges at the poles, given by $\rho = -\nabla \cdot P$. The physical origin of the spontaneous twist is not yet fully understood but likely reflects the tendency for spontaneous spatial variations in polarization[17]. In $N_{TBF}$ phase, droplets adopt a different organization: the heliconical axis. This leads to a non-compensated electric polarization oriented mainly along the meridional directions. Such confinement-induced geometry is fundamentally different from that observed for conventional cholesteric nematics. The $N_{TBF}$ phase behaves more like a layered or columnar system wrapped on a spherical surface, where geometrical frustration leads to dislocations and faceting. The director geometries of polar nematics in confined droplets reveal new organizations created by competition between elastic and electrostatic energetics that will inform ongoing understanding and utility in these polar nematic liquid crystals.

## *Acknowledgements*

This work was supported by the MIT-Poland Lockheed Martin Seed Fund grant award.

# Supporting Information:

## 1. Mixture composition:

Both materials NTBF005 and NF0063 are multicomponent mixtures, they contain several homologues of nJK and 10nJK series[7]. The NTBF005 material contains 60% of JK10n homologues, the minority components are nJK homologues. The NF0063 material is composed of nJK homologues (ca. 70%) and their two ring analogues. Both mixtures contain up to 10% of ferroelectric nematic dimeric compounds[18]. The eutectic composition was calculated using an in-house program based on the CSL equations[19]. The mixtures show following phase sequences:

NTBF005 (heating cycle): $N_{TBF}$ 33.3 $N_F$ 130.8 $N_x$ 133 N 176 Iso (prior to crystallization mixture undergoes transition to polar smectic phase at temperatures below $10^{o}C$)

NF0063 (heating cycle) $N_F$ 66 $N_x$ 73 N 109 Iso.

## 2. Preparation of microdroplets

The emulsions were prepared at room temperature by mixing the liquid-crystalline compound and surfactant in water or glycerin. 1% SDS or Triton water solutions were used as surfactants. The mixtures were vortexed for approximately one minute. The final concentration of liquid crystal in solution was set to be appx. 5 wt%. The resulting samples were transferred into appropriate containers and allowed to equilibrate for approximately 24 h before further characterization.

## 3. Experimental methods:

*Polarizing microscopy:* The liquid-crystalline textures were examined using bright-field and polarized optical microscopy (POM). Bright-field microscopy was used to visualize the droplet morphology, internal optical contrast and defect structures, whereas POM measurements were performed with linear or circular polarizers. The circular polarization (CPOM) setup consists of: linear polarizer, a quarter-wave plate (QWP), sample, QWP and linear analyzer crossed with polarizer. The fast axes of both QWPs are oriented at +45° with respect to the first polarizer. Unlike conventional method of observations with crossed linear polarizers, this setup makes the transmitted light intensity independent of the azimuthal orientation of the sample's optical axis, while retaining sensitivity to its birefringence. Therefore, CPOM is particularly useful when investigating changes in optical retardation, as it minimizes intensity variations arising from changes in the azimuthal orientation of the sample with respect to linear polarizers. Images were also recorded in using conventional POM with linear polarizers. For measurements Zeiss Axio Imager microscope was used.

*Fluorescence imaging:* The fluorescence signal originated either from the weak intrinsic autofluorescence of one of the components of the liquid-crystal mixture or, where applicable, from an added dichroic fluorescent probe. Since the transition dipole moments of the emitting species are preferentially oriented along the molecular long axis, the fluorescence intensity provides information about the local molecular orientation. Images were acquired for different orientations of the droplets relative to the beam propagation direction, either for non-polarized light or under different excitation linear polarization conditions. The dependence of the fluorescence intensity on the excitation polarization was used to identify preferential molecular orientations and to distinguish between bipolar and azimuthally-twisted director configurations. For anisotropic fluorescence imaging, 488 nm excitation wavelength was used, for confocal microscopy - 405 nm.

*Confocal microscopy* was used to obtain spatially resolved information on the liquid-crystalline droplets. Fluorescence imaging was performed using a laser-scanning confocal microscope, allowing the collection of optical sections through the sample with the z-step 0.5 μm. Image stacks were acquired to reconstruct the three-dimensional organization of the droplets.

*Electric-field measurements:* The response of the liquid-crystalline droplets to an applied electric field was investigated using the home made glass containers with copper electrodes placed at the bottom, at the distance ~1-2 mm. In this measurements the droplets were suspended in glycerin. The field was generated using a voltage source and a high-voltage amplifier. The optical response of the droplets was monitored using polarized optical microscope and recorded as a function of the field amplitude, polarity and frequency.

*Spontaneous electric polarization measurements of the material:* The spontaneous electric polarization was determined using the polarization-reversal current method. Liquid-crystalline samples were introduced into cells of 2-5 μm thick equipped with transparent ITO or gold electrodes and without polymer alignment layers. A triangular-wave voltage was applied across the cell using a function generator and a high-voltage amplifier. The resulting current response was monitored by measuring the voltage drop across a resistor connected in series with the sample. Polarization reversal produced characteristic current peaks, which were separated from the capacitive and conductive contributions to the measured current. The spontaneous polarization was calculated by integrating the switching-current peak Measurements were performed as a function of temperature to determine the magnitude of spontaneous polarization in the different liquid-crystalline phases and to establish the temperature range over which ferroelectric order is present.

*Second-harmonic generation microscopy* Second-harmonic generation (SHG) microscopy was employed to probe the non-centrosymmetric organization and polar order of the liquid-crystalline phases. The measurements were performed using laser equipped with a pulsed near-infrared excitation source and appropriate optical filters for the detection of the second-harmonic signal. The fundamental IR beam was focused onto the sample, and the generated second-harmonic radiation at twice the excitation frequency was collected in transmission. The spatial distribution of the SHG signal was recorded for different excitation polarization directions. Measurements were performed using a setup based on a solid-state laser EKSPLA NL202. 9 ns laser pulses at a 10 Hz repetition rate and ~1 mJ pulse energy at $\lambda = 1064$ nm were applied. The pulse energy was adjusted for each sample to avoid its decomposition. The infra-red beam was incident onto a LC homogenous cell of thickness 1.7-20 μm. An IR pass filter was placed at the entrance to the sample and a green pass filter at the exit of the sample.

*X-ray defection* measurements were conducted to study the structure of the LC phases. Both mixtures at room temperature show only broad x-ray reflections, consistent with lack of long range positional order, proving nematic order. The measurements were performed using GADSS Bruker system.

## 4. Modeling of microdroplet structure:

Modelling the intensity of light transmitted through droplets placed between circular polarizers requires the knowledge of the spatial variation of the nematic director inside the droplet. Determining this spatial dependence by minimizing the free energy in a spherically confined $N_F$ or $N_{TBF}$ phase is beyond the scope of this study. Instead, we used ansatzes to describe the director field. The parameters defining the direction of $\vec{n}$ at a position $(x, y, z)$ inside the droplet are shown in Figure S1. The origin of coordination system is located at the droplet center (droplet radius $R_0$) and the droplet symmetry axis is along the axis $z$. The position inside the droplet is described by the distance from the center $r = \sqrt{x^2 + y^2 + z^2}$, the azimuthal angle $\phi = \mathrm{atan2}(y/x)$ and the polar angle $\theta = \arccos(z/r)$. The distance from the $z$ axis is $\rho = \sqrt{x^2 + y^2}$, and the radius of the circular cross-section of the droplet at height $z$ is $\rho_0 = \sqrt{R_0^2 - z^2}$. The orientation of director is given by the azimuthal angle $\gamma$ and polar angle $\beta$.

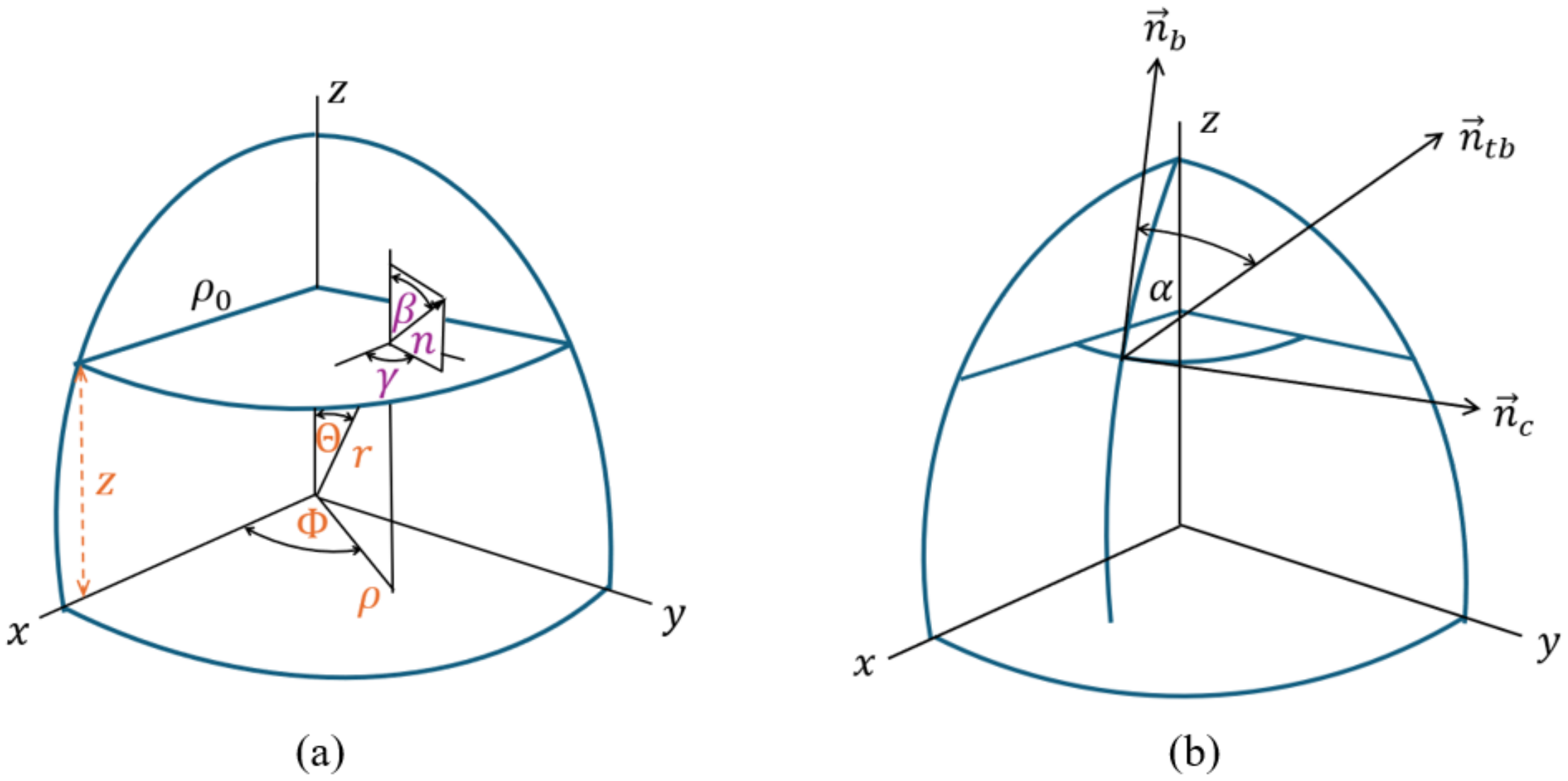

**Figure S1. Parameter defining the structure of director in microdropet:** (a) The position within the droplet is determined by the distance from the center ($r$), the polar angle ($\Theta$), and the azimuthal angle ($\Phi$). The distance from the $z$ axis is $\rho = \sqrt{x^2 + y^2}$, and the radius of the circular cross-section at height $z$ is $\rho_0 = \sqrt{R_0^2 - z^2}$. The angles $\gamma$ and $\beta$ specify the azimuthal and polar orientation of the local director, respectively. (b) The director fields for the concentric, twisted bipolar, and bipolar configurations are $\vec{n}_c$, $\vec{n}_{tb}$ and $\vec{n}_b$, respectively, and $\alpha$ is the angle between $\vec{n}_{tb}$ and $\vec{n}_b$. Adapted from[20].

The ansatz for the bipolar configuration is[20]:

$$\beta_b = \left(\theta - \frac{\pi}{2}\right)\frac{\rho}{\rho_0}, \qquad \gamma_b = \phi, \tag{1}$$

$$\vec{n}_b = (\sin\beta_b \cos\gamma_b, \sin\beta_b \sin\gamma_b, \cos\beta_b). \tag{2}$$

The concentric configuration is given by the following ansatz[20]:

$$\beta_c = \frac{\pi}{2}, \qquad \gamma_c = \phi + \frac{\pi}{2}, \tag{3}$$

$$\vec{n}_c = (\sin\beta_c \cos\gamma_c, \sin\beta_c \sin\gamma_c, \cos\beta_c) . \tag{4}$$

The twisted bipolar configuration is obtained by combining the bipolar and concentric configurations[20]:

$$\vec{n}_{tb} = \vec{n}_b \cos\alpha + \vec{n}_c \sin\alpha , \tag{5}$$

where $\vec{n}_b$ and $\vec{n}_c$ are given by Eqs. (2) and (4) and $\alpha$ is the angle between $\vec{n}_b$ and $\vec{n}_{tb}$ (Figure S1(b)). In the bipolar and twisted bipolar configurations, the director is undefined at two point defects located at opposite poles of the droplet, whereas in the concentric configuration, it is undefined along a line defect coinciding with the droplet axis.

We assume two types of radial dependence of $\alpha$ on $\rho$: linear and exponential. The linear dependence[1] is given by

$$\alpha = \alpha_0 \frac{\rho}{\rho_0} , \tag{6}$$

where $\alpha_0$ is the angle between $\vec{n}_b$ and $\vec{n}_{tb}$ at the droplet surface. The exponential dependence is modelled as proposed in Ref. 20

$$\alpha = \frac{\pi}{2} \delta \left[ 1 - e^{-\frac{\xi\rho}{\rho_0}} \right] , \tag{7}$$

with the parameter $\delta$ related to the surface angle $\alpha_0$ and the parameter $\xi$ by:

$$\delta = \frac{2\alpha_0}{\pi(1 - e^{-\xi})} . \tag{8}$$

In the experimental setup used to observe POM textures, circularly polarized light was incident on the droplet. It was generated by passing light through a linear polarizer, whose transmission axis was taken to lie along the $z$ direction, followed by a quarter-wave plate with its fast axis at $45°$ to the polarizer transmission axis. On the opposite side of the droplet, the transmitted light passed through another quarter-wave plate and a linear polarizer. The fast axes of the two quarter-wave plates were parallel, as were the transmission axes of the two linear polarizers.

Let us first consider the case of the light incident in the direction perpendicular to the droplet axis, which lies along the $z$ axis (see Figure S2(a)). Light of wavelength $\lambda$ propagates along $y$, so $\vec{k} = (0, k, 0)$ with $k = 2\pi/\lambda$. The electric displacement field ($\vec{D}_{in}$) of the incident circularly polarized light has components in the $x$ and $z$ directions with equal amplitudes and a phase difference of $\pi/2$. The liquid crystal is optically uniaxial, with the optic axis along the local nematic director. The incident electric displacement field can therefore be expressed as a linear combination of two eigenwaves: the ordinary wave, with its electric displacement perpendicular to the plane defined by $\vec{k}$ and $\vec{n}$ (unit vector $\vec{e}_o$), and the extraordinary wave, with its electric displacement in this plane and perpendicular to $\vec{e}_o$ (unit vector $\vec{e}_e$):

$$\vec{e}_o = \frac{\vec{n} \times \vec{k}}{|\vec{n} \times \vec{k}|} , \qquad \vec{e}_e = \frac{\vec{e}_o \times \vec{k}}{|\vec{e}_o \times \vec{k}|} , \tag{9}$$

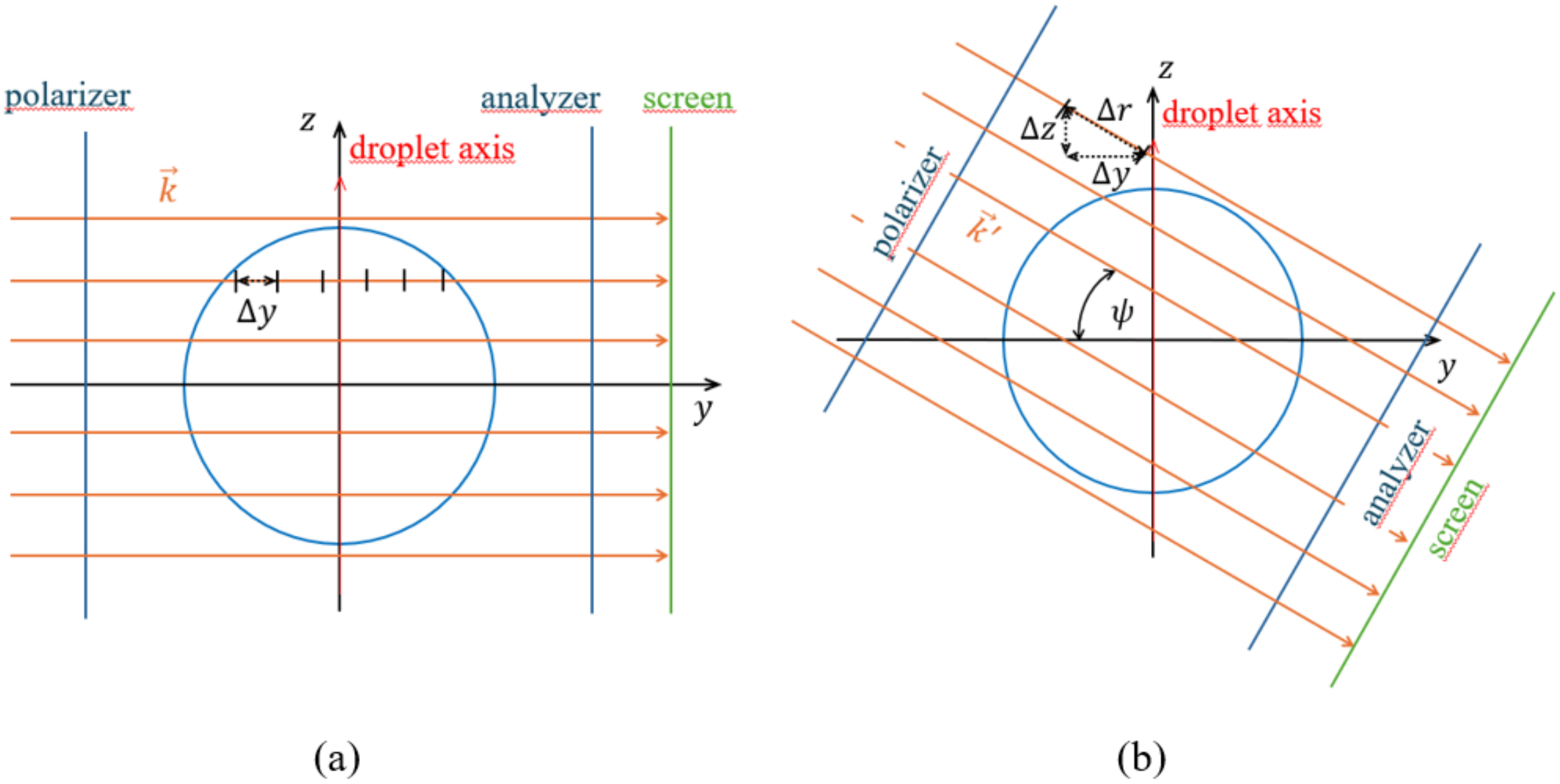

**Figure S2. Light propagation through a liquid crystal droplet:** (a) with wave vector $\vec{k}$ perpendicular to the droplet axis and (b) with wave vector $\vec{k}'$ making an angle $\pi/2 - \psi$ with the droplet axis; $\Delta r$, $\Delta y$, and $\Delta z$ denote the discretization steps used in the numerical simulation. The circular polarizer and analyzer consist of a linear polarizer with its transmission axis along the $z$ axis and a quarter-wave plate with its fast axis at $45°$ to the linear polarizer transmission axis.

In our model, we neglect refraction at the droplet–water interface and assume straight light paths through the droplets. For a given pair of coordinates $(x, z)$, light enters the droplet at $y = -y_0$, where $y_0 = \sqrt{R_0^2 - x^2 - z^2}$. The incident electric displacement field can therefore be expressed as

$$\vec{D}_{in}(-y_0) = D_o(-y_0)\,\vec{e}_o(-y_0) + D_e(-y_0)\,\vec{e}_e(-y_0)\,, \tag{10}$$

with $D_o(-y_0) = \vec{D}_{in}(-y_0) \cdot \vec{e}_o(-y_0)$ and $D_e(-y_0) = \vec{D}_{in}(-y_0) \cdot \vec{e}_e(-y_0)$.

The refractive index of the extraordinary wave $n_E$ depends on the angle $\varphi$ between $\vec{k}$ and $\vec{n}$ as

$$n_E(\varphi) = \frac{n_o n_e}{\sqrt{n_e^2 \cos^2\varphi + n_o^2 \sin^2\varphi}}\,, \tag{11}$$

where $n_o$ and $n_e$ are the ordinary and extraordinary refractive indices of the material, respectively. Since the direction of the optic axis varies across the droplet, the light path is divided into thin slices of thickness $\Delta y = R_0/N$, within each of which the director orientation is assumed to be constant. The number of slices thus depends on the length of the light path through the droplet.

Upon propagation through the first slice, the two eigenwaves acquire different phase shifts:

$$\vec{D}_{out}(-y_0 + \Delta y) = D_o(-y_0)\,\vec{e}_o(-y_0)\,e^{ikn_o\Delta y} + D_e(-y_0)\,\vec{e}_e(-y_0)\,e^{ikn_E(-y_0)\Delta y}\,. \tag{12}$$

The output electric displacement field from each slice becomes the input field for the next slice, where the local polarization eigenvectors and extraordinary refractive index are recalculated. In general, for $j = 0,1,2, \ldots$

$$\vec{D}_{out}(-y_0 + (j+1)\Delta y) = D_o \, \vec{e}_o \, e^{ikn_o\Delta y} + D_e \, \vec{e}_e \, e^{ikn_E\Delta y} \, , \tag{13}$$

where $D_o$, $D_e$, $\vec{e}_o$, $\vec{e}_e$ and $n_E$ evaluated at $-y_0 + j\Delta y$. The iteration continues until the light reaches the exit surface of the droplet at $y = y_0$, yielding $\vec{D}_{out}(y_0)$. The transmitted light then passes through the second quarter-wave plate, the fast axis of which is parallel to that of the first quarter-wave plate. The components of the electric displacement field after passing through this plate are calculated as

$$\begin{pmatrix} D_{qw,x} \\ D_{qw,z} \end{pmatrix} = \frac{1}{2} \begin{pmatrix} 1+i & 1-i \\ 1-i & 1+i \end{pmatrix} \begin{pmatrix} D_{out,x}(y_0) \\ D_{out,z}(y_0) \end{pmatrix} \, . \tag{14}$$

Finally, the light passes through a linear analyzer with its transmission direction along the $z$ axis. Intensity of the transmitted light is thus proportional to $\left|D_{qw,z}\right|^2$.

To account for the different orientations of droplets relative to the fixed optical setup, we keep the droplet coordinate system unchanged and rotate the propagation direction and polarization vectors by an angle ψ about the x axis (Figure S2(b)). The wave vector becomes $\vec{k}' = (0, k\cos\psi, -k\sin\psi)$ and the polarization vectors are expressed in the transverse basis defined by the $x$ axis and the unit vector $\vec{u} = (0, \sin\psi, \cos\psi)$. The light propagates along $\vec{k}'$ in steps of $\Delta r$, corresponding to $\Delta y = \Delta r\cos\psi$ and $\Delta z = -\Delta r\sin\psi$. At each step, the electric displacement field is calculated using the same procedure as described above, with $\vec{k}$ replaced by $\vec{k}'$ and the local director evaluated at the corresponding position. The quarter-wave plates and linear polarizers are treated in the rotated transverse basis, using the same Jones matrices as for perpendicular incidence.

A convenient way to estimate the parameter values that reproduce the observed POM textures is to consider light incident along the droplet axis ($\psi = 90°$) and perpendicular to it ($\psi = 0°$). For the droplets with a concentric configuration, the birefringence at room temperature is known to be in the range $0.12 - 0.13$ (see Figure S9). The droplet radius can be estimated from the microscopy images. For light propagating along the droplet axis, the transmitted intensity can be expressed analytically as

$$I = \sin^2\left(\frac{2\pi\Delta n}{\lambda}\sqrt{R_0^2 - \rho^2}\right) \, . \tag{15}$$

The positions of the dark fringes are determined by the condition that the argument of the sine function in eq. (15) equals an integer multiple of $\pi$. Comparison with the experimental texture yields $\Delta n \approx 0.13$, consistent with the independently determined birefringence. The same value also provides good agreement with the observer POM texture for light incident perpendicular to the droplet axis.

Droplets with a twisted bipolar structure are more challenging to model. Here, we fixed the birefringence to $\Delta n = 0.17$ (see Figure S9) and estimated the radii of selected droplets from their experimental POM textures. We then varied the parameters $\alpha_0$ and $\xi$ to reproduce the main features of the observed POM textures at $\psi = 0$ and $\psi = 90°$. Figure S3 shows the simulated textures for different combinations of $\alpha_0$ and $\xi$, with light incident perpendicular to the droplet axis. In this orientation, the overall fringe pattern is relatively insensitive to variations of $\alpha_0$ and $\xi$. For light propagating along the droplet axis, however, the dependence is much more pronounced (Figure S4), note that the projections correspond to different droplets with different radii). Comparison with experimental textures also suggest a dependence of both parameters on droplet size, with smaller $\alpha_0$ and $\xi$ providing better agreement for smaller droplets.

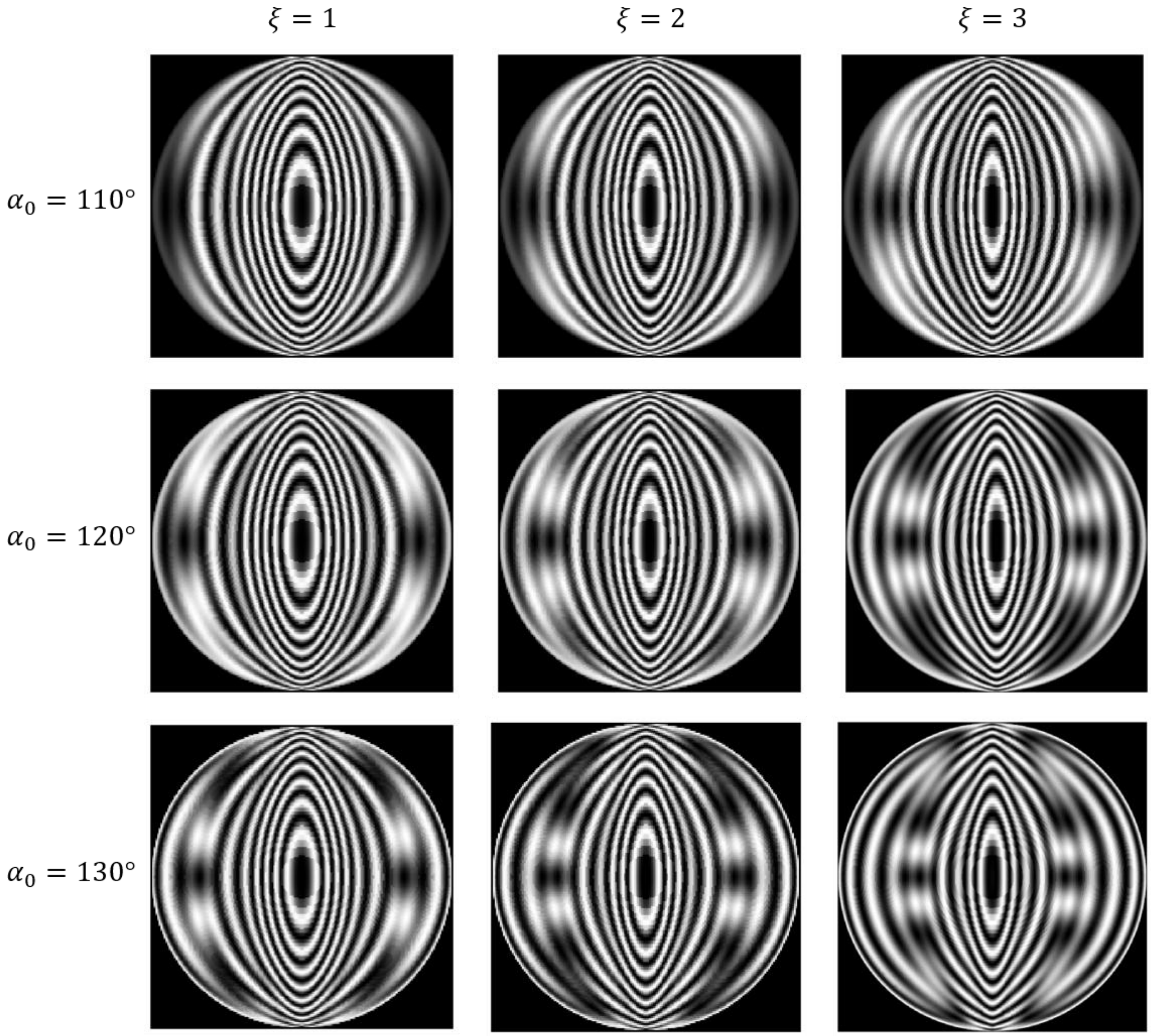

**Figure S3. Simulated POM textures for the twisted bipolar configuration** for the circularly polarized light, incident perpendicular to the droplet axis ($\psi = 0$). The parameter $\alpha_0$ (maximum twist angle) varies between rows and $\xi$ (parameter describing the twist profile) between columns, as indicated. The droplet radius is $R_0 = 15.5\ \mu\mathrm{m}$, and the birefringence $\Delta n = 0.17$.

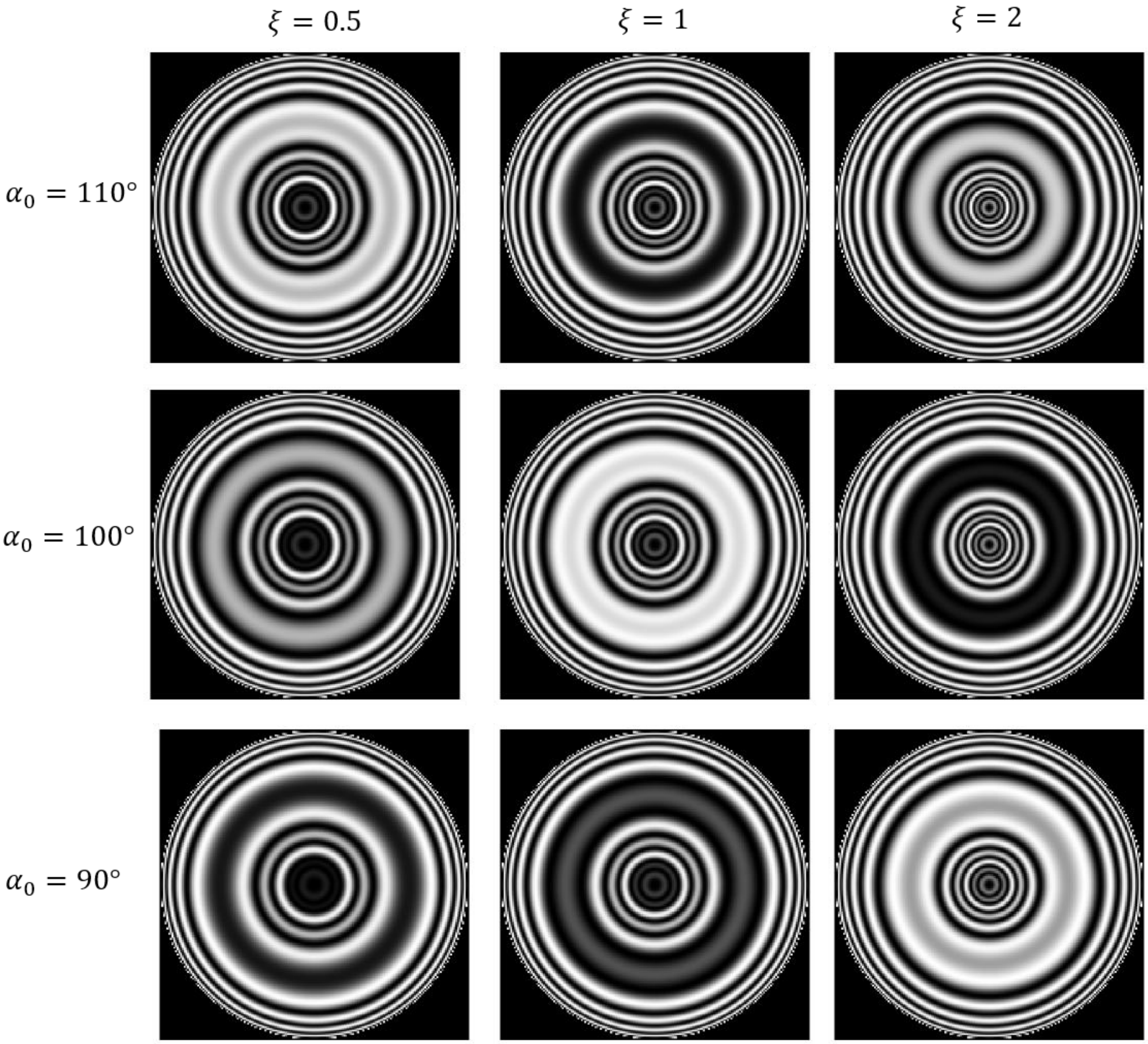

**Figure S4. Simulated POM textures for the twisted bipolar configuration** for the light incident along the droplet axis ($\psi = 90°$). The parameter $\alpha_0$ (maximum twist angle) varies between rows and $\xi$ (parameter describing the twist profile) between columns, as indicated. The droplet radius is $R_0 = 11.5\ \mu\text{m}$, and the birefringence $\Delta n = 0.17$.

# 5. Material characterization:

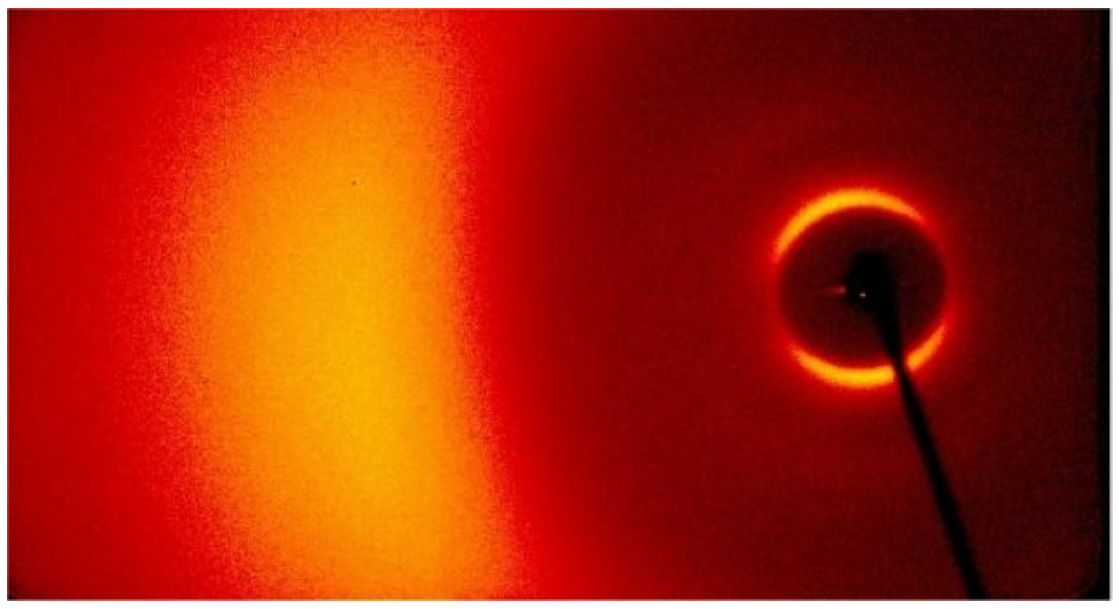

**Figure S5. X-ray diffraction.** Two-dimensional x-ray diffraction pattern taken for NTBF005 sample at room temperature; broad, diffused diffraction signals prove lack of long-range positional order of molecules, evidencing nematic structure.

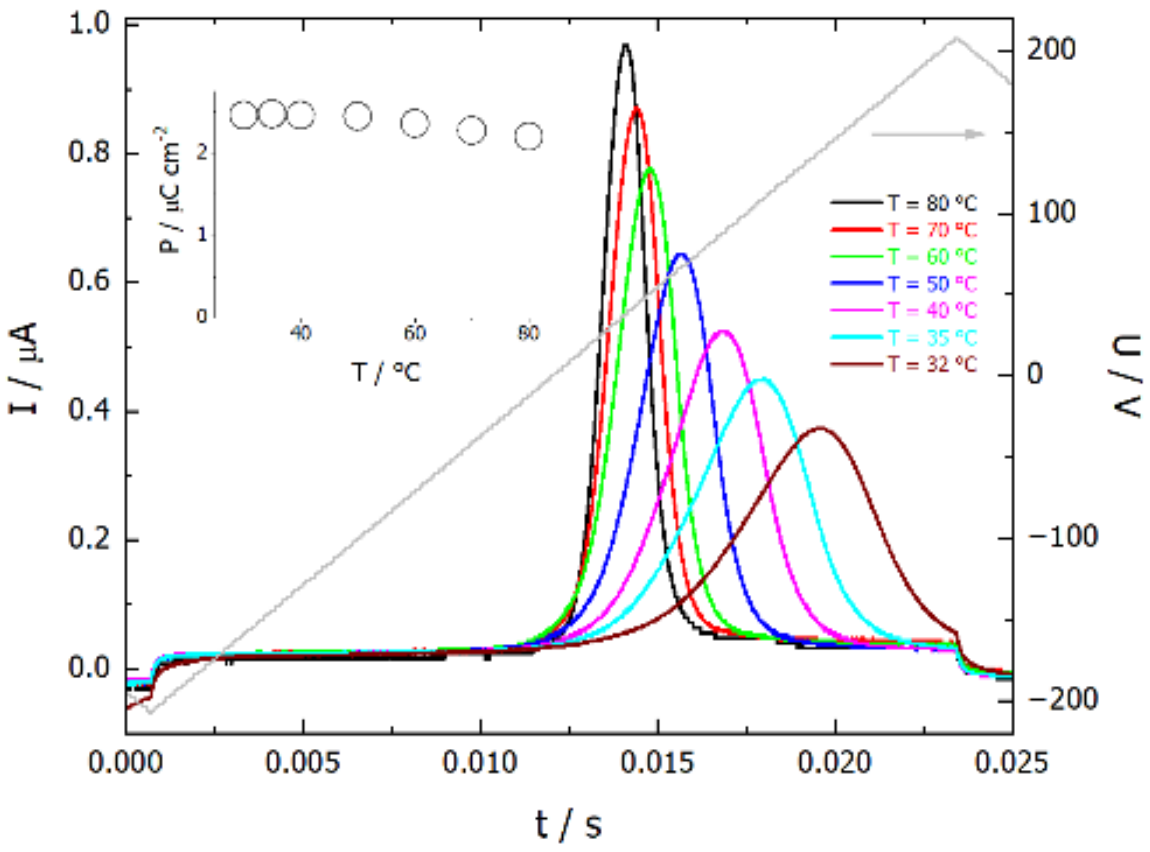

**Figure S6. Spontaneous electric polarization.** Polarization switching current profiles recorded in $N_F$ and $N_{TBF}$ phases of material NTBF005 upon application of triangular wave voltage. In inset: values of polarization obtained by integration of current peak, vs. temperature.

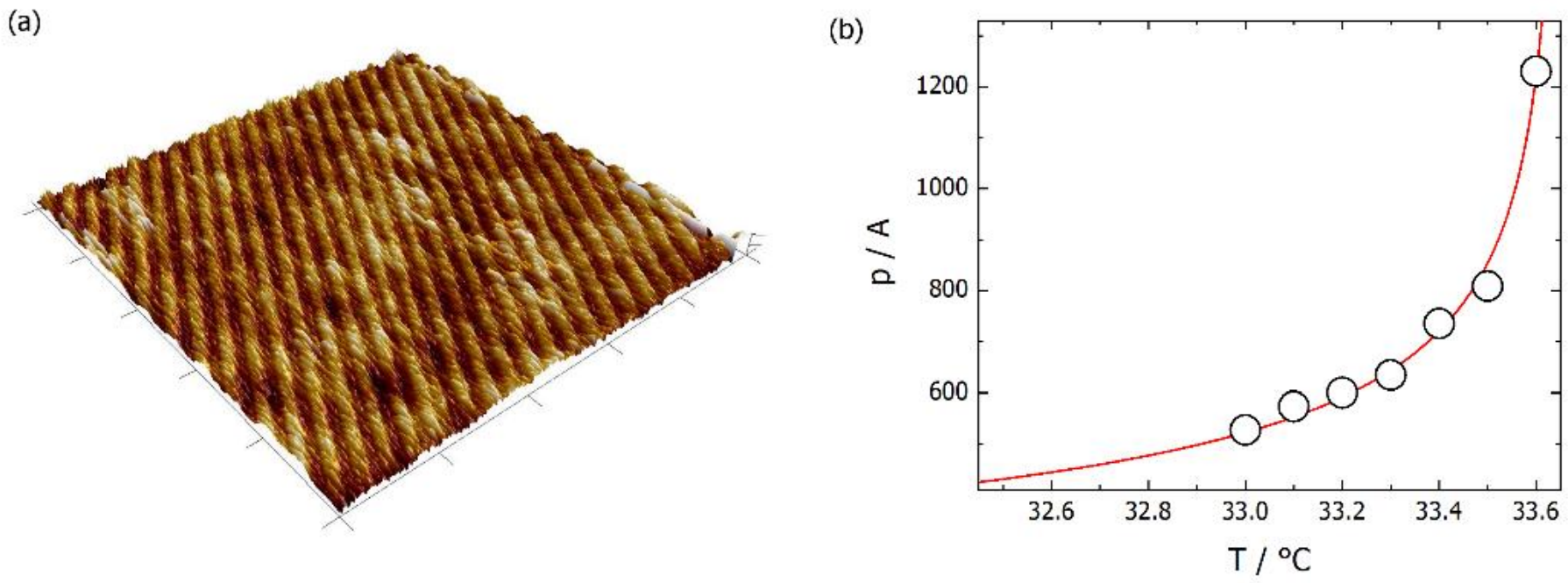

**Figure S7. Helical structure of $N_{TBF}$ phase of NTBF005 material.** (a) AFM image (10x10 $\mu m^2$) of the NTBF005 sample surface taken at room temperature, the distance between the lines, 440 nm, is related to helical periodicity (b) helical pitch length measured by diffraction of green light ($\lambda$=520 nm) on the free-upper-surface sample of NTBF005 material. The helix critically unwinds on heating on approaching the $N_F$ phase.

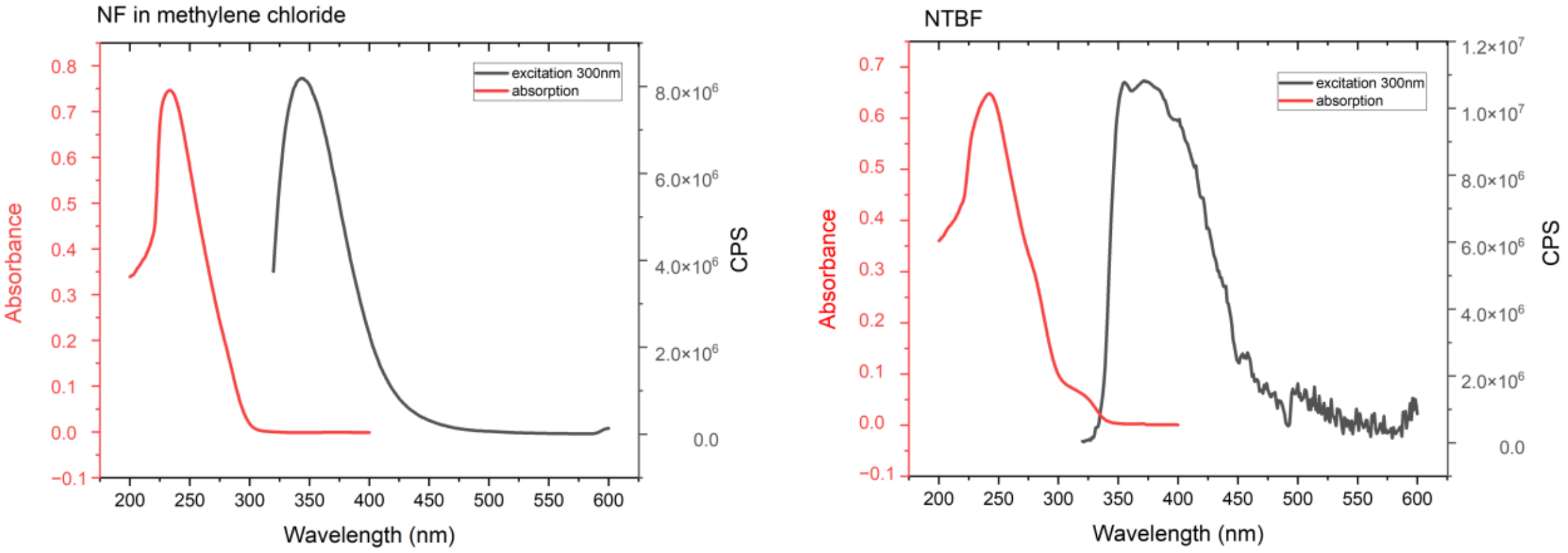

**Figure S8. UV-VIS absorption and fluorescence** of materials NF0063and NTBF005, measured in $CH_2Cl_2$.

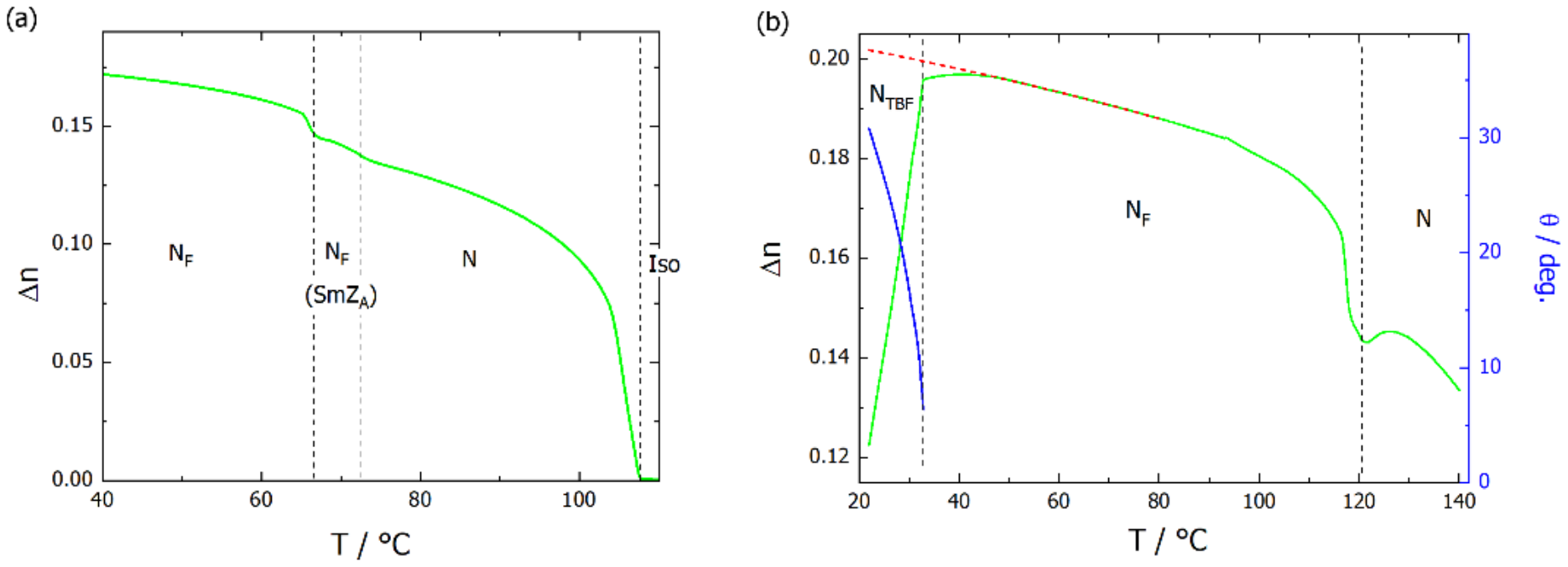

**Figure S9. Birefringence vs. temperature** for: (a) NF0063 and (b) NTBF005**.** The N – $N_X$ ($SmZ_A$) – $N_F$ phase transitions are characterized by a step-like increases in birefringence (Δn, green lines), whereas the $N_F$ – $N_{TBF}$ phase transition is accompanied by a continuous decrease in birefringence due to formation of heliconical structure. The conical tilt angle in the $N_{TBF}$ phase (blue line) was calculated from the reduction in birefringence relative to the value extrapolated from the $N_F$ phase (red dashed line).[21]

## 6. Additional results

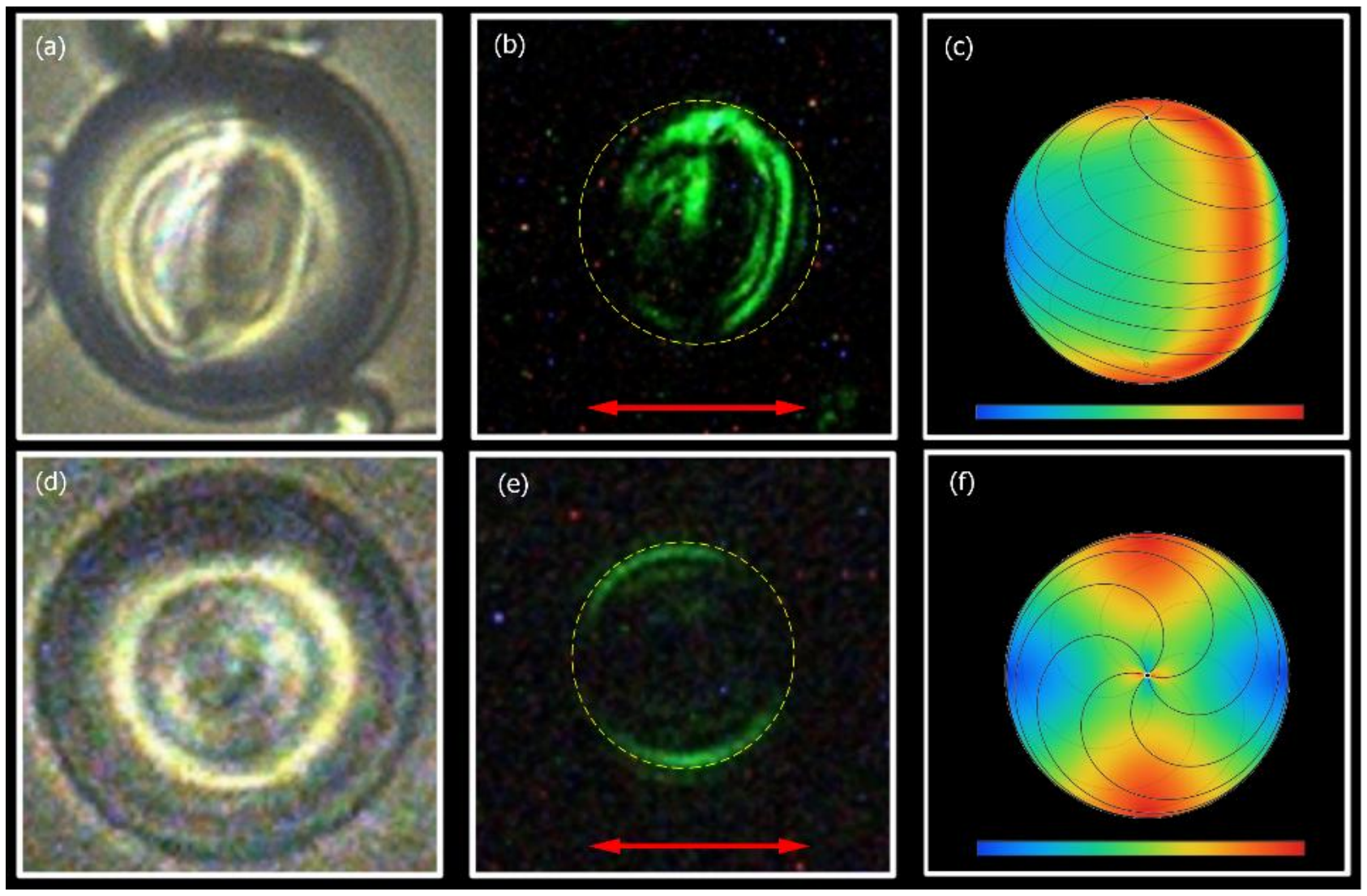

**Figure S10. Second harmonic generation (SHG) from $N_F$ droplets,** the droplets were oriented with bipolar axis slightly tilted ($\psi \approx 15^o$) (a-c) or parallel ($\psi \approx 90^o$) (d-f) to the incident light. (a) and (d) bright field images, (b) and (e) SHG images (recorded with 530 nm band-pass filter), red arrows show the direction of electric field of incident IR light (1064 nm), yellow circles show the circumference of the droplet. (c and f) Models of bipolar twisted droplet, color map represents regions in which average orientation of the director field projected onto the viewing plane ranges from vertical alignment (blue) to horizontal (red). For $N_F$ phase, regions in which electric field of incident beam is parallel to the director (red regions) should be strongly SHG active. The diameter of the droplet is $\approx 70$ $\mu$m.

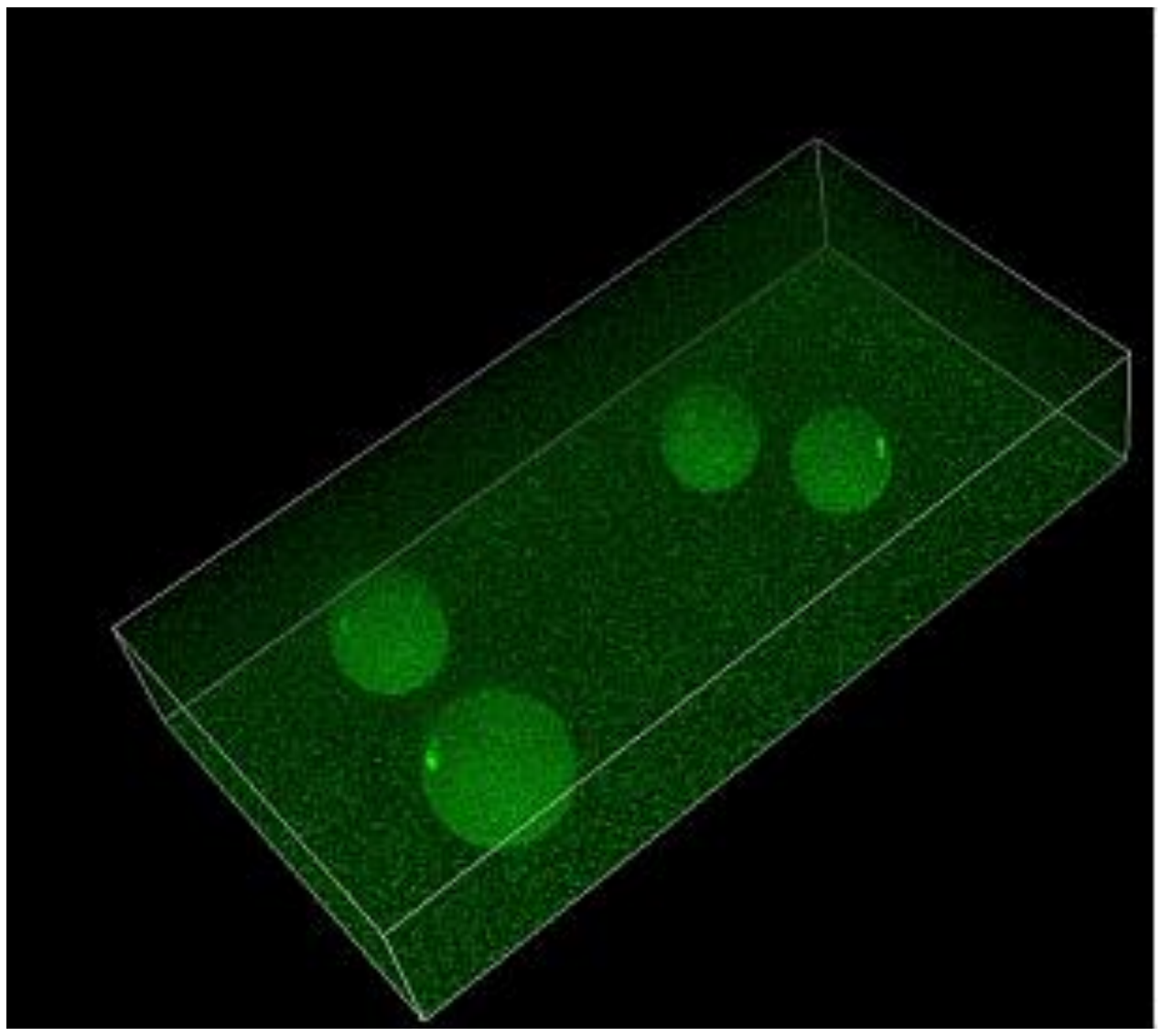

**Figure S11. Confocal microscopic image of $N_{TBF}$ droplets,** it reveals an asymmetric fluorescence, with distinctly different intensity in the regions adjacent to the poles. This spatial heterogeneity may be attributed to an uneven distribution of the dye component within the mixture**.**

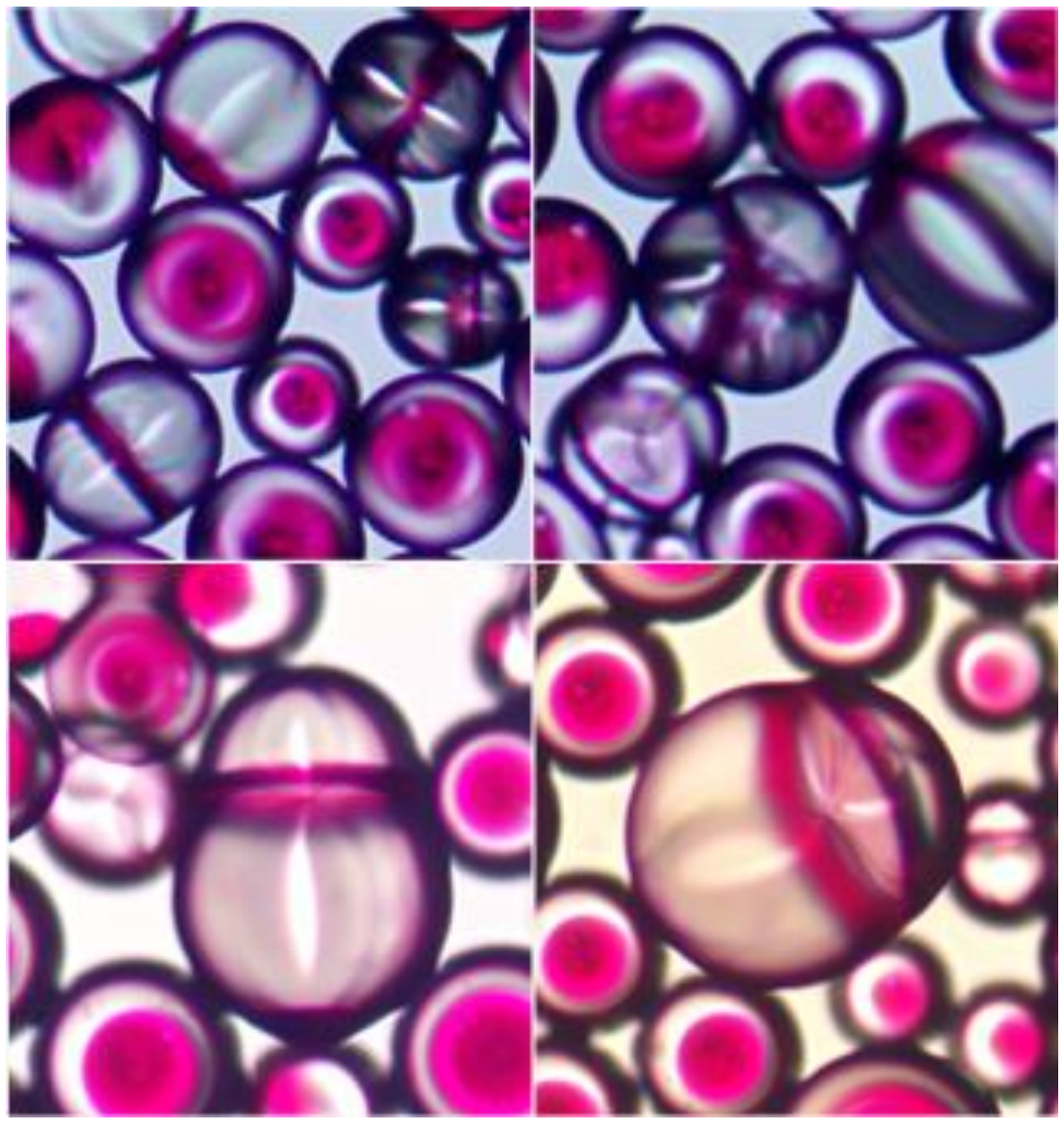

**Figure S12 Coalescence of the droplets**: The droplets readily coalesce when oriented with their dye-enriched poles facing each other. This process results in the formation of a larger droplet, in which the original coalescence interface remains visible as a dye-rich band at the droplet periphery, marking the location of the initial contact between the two droplets.

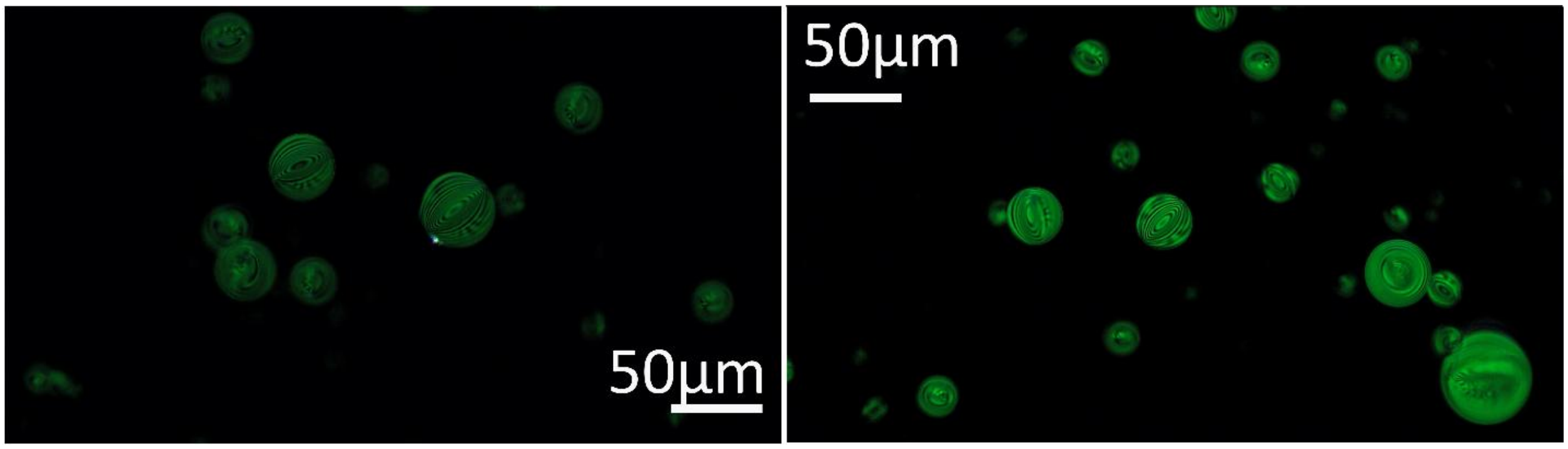

**Figure S13. The $N_F$ droplets with different orientation to the beam propagation direction,** observed between crossed circular polarizers.

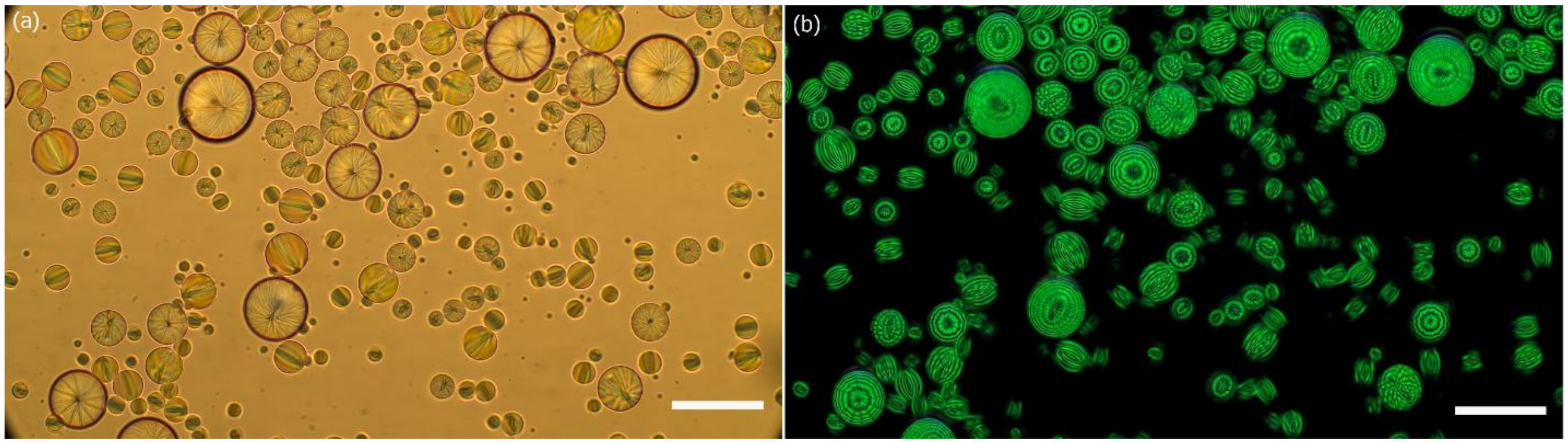

**Figure S14. The $N_{TBF}$ droplets with different orientation to the beam propagation direction;** observed with nonpolarized light (a) and between crossed circular polarizers (b). Scale bars correspond to 50 μm.

## 7. Supplementary References